\documentclass[reprint,superscriptaddress,preprintnumbers,amsmath,amssymb,aps,prl,longbibliography]{revtex4-2}

\usepackage{graphicx}
\usepackage{xcolor}
\usepackage[sort&compress]{natbib}
\usepackage{amsmath,amssymb,bm,bbm,slashed,subdepth}
\usepackage[colorlinks=true,urlcolor=blue,citecolor=blue,linkcolor=red]{hyperref}
\usepackage{cleveref}
\usepackage{booktabs,tabularx}
\usepackage{mathtools}
\usepackage{physics}
\usepackage{comment}

\newcommand{\rofoneatom}{\left.\frac{dR}{d\Omega}\right|_{\substack{
    \text{single}\\
    \text{atom}}}}

\begin{document}

\title{
Dark Matter Direct-Detection Experiments as Gravitational-Wave Telescopes at X-Ray Frequencies
}

\author{Pablo Figueroa}
\email{pablo.figueroa@ific.uv.es}
\affiliation{Instituto de F\'isica Corpuscular (IFIC), Universitat de Val\`encia-CSIC,
Parc Cient\'ific UV, C/ Catedr\'atico Jos\'e Beltr\'an 2,
E-46980 Paterna, Spain}

\author{Camilo Garc\'ia-Cely}
\email{camilo.garcia@ific.uv.es}
\affiliation{Instituto de F\'isica Corpuscular (IFIC), Universitat de Val\`encia-CSIC,
Parc Cient\'ific UV, C/ Catedr\'atico Jos\'e Beltr\'an 2,
E-46980 Paterna, Spain}

\author{Giacomo Landini}
\email{giacomo.landini@lnf.infn.it}
\affiliation{INFN, Laboratori Nazionali di Frascati,
C.P. 13, I-00044 Frascati, Italy}

\begin{abstract}

We propose a new strategy for probing high-frequency gravitational
waves (GWs) through their conversion into electromagnetic radiation in the microscopic
electric fields of atoms, opening the possibility of using dark matter direct-detection
experiments as GW telescopes.
We derive the conversion cross section in atomic targets
and show that the conversion in crystals is coherent when the Bragg condition is satisfied.
Using data from liquid-xenon experiments, we obtain world-leading
laboratory constraints on GWs at X-ray frequencies, reaching a $(S_h^{\rm noise})^{1/2}
\sim 10^{-36}\,\mathrm{Hz}^{-1/2}$ at $f\sim 10^{19}\,\mathrm{Hz}$.
These results significantly extend those of CAST,
previously the only laboratory experiment constraining
GWs above $10^{17}\,\mathrm{Hz}$.
We also investigate crystalline detectors, including SuperCDMS
and RES-NOVA, where Bragg conversions may, in principle, enable directional GW searches.
Although detecting  astrophysical and cosmological GW signals
remains a challenge across high-frequency GW searches,
our results open a new experimental avenue beyond the reach
of conventional interferometers.
\end{abstract}

\maketitle

\textbf{Introduction.} Gravitational-wave (GW) astronomy currently spans frequencies from the
nanohertz band probed by pulsar-timing arrays to the audio band explored
by ground-based interferometers. Extending GW observations beyond
${\cal O}(10\,{\rm kHz})$ has recently become an active area of research,
motivating a broad range of detector concepts and source studies
\cite{Aggarwal:2025noe}. This high-frequency regime may provide access
to primordial processes, compact exotic objects, and other sources
inaccessible to conventional interferometers.

One approach is the conversion of GWs into electromagnetic radiation in a background electromagnetic field, known as the inverse Gertsenshtein
effect~\cite{Gertsenshtein,Boccaletti1970}.  The
process is analogous to the Primakoff effect, in which an axion converts
into a photon in an external electromagnetic field. This correspondence
has motivated the reinterpretation of axion-search concepts, including
helioscopes~\cite{Ejlli:2019bqj}, resonant
cavities~\cite{Berlin:2021txa,Berlin:2023grv,Domcke:2024mfu}, and
lumped-element detectors~\cite{Domcke:2022rgu,Domcke:2023bat}, as
high-frequency GW detectors; see Ref.~\cite{Aggarwal:2025noe} for a
review. These proposals typically rely on magnetic fields at the
multi-tesla scale.

\begin{figure}[t]
\includegraphics[width=\columnwidth]{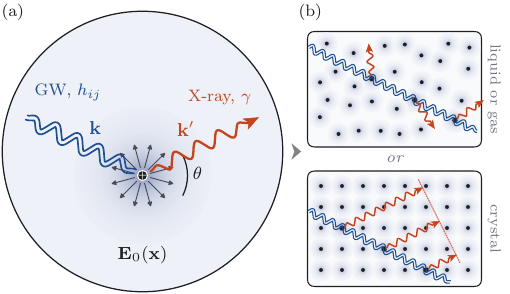}
\caption{(a)~Conversion of a GW  into an X-ray in
the electric field $\mathbf{E}_0(\mathbf{x})$ of a single atom. (b)~In a liquid or
gas, emission from different atoms is incoherent and the rate scales with the
number of atoms; in a crystal it adds coherently when
$\mathbf{k}-\mathbf{k}'=\mathbf{G}$ (von Laue condition of Bragg scattering).}
\label{fig:sketch}
\end{figure}

Here, we instead propose to exploit the conversion of an incident GW in the electric field of atoms~\footnote{We presented this detection strategy publicly in September 2026 at the Galileo Galilei Institute for Theoretical Physics~\cite{GarciaCely:GGI2026}.}. At atomic distances this microscopic field reaches
${\rm E}_0\sim10^{11}$--$10^{12}\,\mathrm{V/m}$ (equivalent to
${\rm E}_0/c\sim10^2$--$10^3\,\mathrm{T}$), far exceeding laboratory magnets. As illustrated in Fig.~\ref{fig:sketch}, we consider two types of targets: noble-gas liquids, employed in ton-scale dark matter (DM) direct-detection experiments, where the atoms are randomly distributed, and cryogenic crystals, where they are arranged periodically throughout the lattice. 

The large exposures achieved by ton-scale detectors such as XENONnT~\cite{XENON:2022ltv}, PandaX-4T~\cite{PandaX:2024cic}, and LZ \cite{LZ:2025zpw} have been exploited to put stringent constraints on conversion of solar axions into photons. We show that a similar analysis yields competitive laboratory constraints on GWs at very high frequencies. 
We then turn to crystal targets, where GW-to-photon
conversion is coherently enhanced by Bragg diffraction and the
conversion rate factorizes into a localized interaction and a purely
crystallographic contribution. The latter is identical to that governing
coherent Primakoff conversion in crystal searches for solar
axions~\cite{Buchmuller:1989rb,Paschos:1993yf,Creswick:1997pg}. Although graviton--photon conversion in Coulomb fields has long been
studied theoretically~\cite{Voronov:1973kga,Galtsov:1974yu}, its coherent
Bragg enhancement in a periodic crystal has not previously been
recognized. Existing semiconductor experiments such as SuperCDMS~\cite{SuperCDMS:2022kse}
and the emerging large-scale RES-NOVA \cite{RES-NOVACollaboration:2025stq} already combine sizable crystalline targets, low backgrounds, and
excellent energy resolution.

Our framework suggests a new strategy for high-frequency GW detection, based on the GW conversion in electric fields, and
exploiting the large exposures of ton-scale DM detectors and the Bragg enhancement in cryogenic crystal detectors. The keV-MeV energy ranges covered by these experiments enable searches for GWs at frequencies $f\sim 10^{17-21}$ Hz, a largely unexplored region of the GW spectrum. We organize the discussion as follows. We start by reviewing GW-to-photon conversion in atomic targets, followed by the calculation of the expected signals in DM detectors. We then determine their noise-equivalent strain and derive upper bounds on the characteristic GW amplitude. Finally, we extend the analysis to crystalline targets.  Full details of
the calculations are provided in the Supplemental Material (SM).
Throughout, we use Heaviside--Lorentz units and $\hbar=c=1$ unless stated otherwise.

\textbf{The Gertsenshtein effect  in atomic fields.}  As a GW  propagates through a material, it interacts with its microscopic
electric field, inducing the emission of electromagnetic radiation. We find that the conversion cross section for unpolarized GWs and an individual  atom is~\footnote{See SM  for polarized GWs, for which the cross sections have different angular dependences.} 
\begin{align}
  \frac{\mathrm{d} \sigma}{\mathrm{d} \Omega} = \frac{1}{2}\, \alpha G \, \cot^2\!\frac{\theta}{2} \left(1+\cos^2\theta\right) |F(\textbf{q})|^2\,,
 \label{eq:GWs}
\end{align}
where $G$ is Newton's gravitational constant, $\alpha$ is the
fine-structure constant, and $\theta$ is the
scattering angle between the incident GW and the outgoing
electromagnetic wave, as illustrated in Fig.~\ref{fig:sketch}.
The atomic form factor $F(\mathbf q)$ depends on the momentum
transfer $\mathbf q=\mathbf k-\mathbf k'$, where $\mathbf k$
and $\mathbf k'$ are the wave vectors of the incident GW
and outgoing photon, respectively. As we focus on the X-ray band, the recoil of the nucleus is negligible, which implies that the initial and final frequencies are the same --denoted as $\omega$-- and the momentum transfer is $ |\mathbf{q}|=2\omega \sin(\theta/2)$. 
 
The cross section in Eq.~\eqref{eq:GWs} has been computed in two equivalent
ways: as the scattering of a graviton off the atomic electric field
using standard perturbation theory (see, e.g.,~\cite{Garcia-Cely:2024ujr,
DeLogi:1977qe}), or by solving Maxwell's equations with the effective current
induced by a GW with the techniques of Ref.~\cite{Domcke:2022rgu}. In this approach, the emitted radiation is generated by 
the effective current  
\begin{equation}
\mathbf j_{\rm eff}=-i\omega\mathbf P,
\qquad
P_i=-h_{ij}(E_0)_j\,,
\end{equation}
where $h_{ij}$ is the transverse-traceless GW metric perturbation and $\mathbf{E}_0$ the atomic electric field.   This approach makes 
transparent that $F(\mathbf{q})$ is the Fourier transform of the target's charge
distribution. 

This process is the GW analogue of the inverse Primakoff conversion of axions
into photons, for which 
\begin{align}
  \frac{\mathrm{d} \sigma}{\mathrm{d} \Omega} = \frac{\alpha\,g_{a\gamma\gamma}^2}{16\pi}
\cot^2\frac{\theta}{2}\,
|F(\mathbf{q})|^2\,.
 \label{eq:axions}
\end{align} 
This cross section can also be derived using Feynman diagram techniques~\cite{Raffelt:1985nk} or using the effective current approach with $\mathbf j_{\rm eff}=\boldsymbol{\nabla}\times\mathbf M$ and $\mathbf{M}=g_{a\gamma\gamma} a {\bm E}_0 $~\cite{McAllister:2018ndu,Tobar:2018arx,Ouellet:2018nfr}.

In a detector containing $N$ atoms, GW-to-photon conversion may occur coherently or incoherently. In the incoherent case, as in gases and liquids, the differential event rate is
\begin{equation}\label{event_rate_crystals}
    \frac{d^2R}{d\omega d\Omega }
    = 
    N\frac{d\Phi}{d\omega} \frac{d\sigma}{d\Omega} \,,
\end{equation}
where  $d\Phi/d \omega$ is the differential GW number flux reaching the detector. For a monochromatic source $d\Phi / d \omega = \Phi\, \delta (\omega - \omega_{0})$.
For an isotropic stochastic background, the flux is related
to the GW energy density $\rho_{\rm GW}$ and the strain
power spectral density $S_h(f)$ through~\cite{Maggiore:2007ulw}
\begin{equation}\label{energy_flux}
    \omega^2\frac{d\Phi}{d\omega}
    =
    \frac{d\rho_{\rm GW}}{d\ln\omega}
    =
    \frac{\pi}{2G}f^3S_h(f)\,,
\end{equation}
where $ f=\omega/2\pi$. 
Incoherent GW conversion might take place in underground DM direct detection experiments such as XENONnT and PandaX-4T which use liquid xenon as their target material. In this case, the energy deposited in the detector is approximately equal to the energy of the emitted photon, which is subsequently absorbed producing electron-like recoil events~\cite{Dent:2020jhf, XENON:2022ltv, PandaX:2024cic, LZ:2025zpw}. The deposited energy is therefore converted into scintillation photons $n_{\gamma}^{\rm sct}$ and ionization electrons $n_e^{\rm ion} $, which generate the prompt $S_1$ and the delayed $S_2$ signals, respectively. Their sum provides a measure of the total deposited energy, $E_{\rm rec} \simeq W (n_{\gamma}^{\rm sct} + n_{e}^{\rm ion})$, with $W$ denoting the mean energy required to produce a single quantum (photon or electron) in liquid xenon \cite{Essig:2017kqs}. 

Then, the observable energy spectrum is obtained by convolving the conversion rate with the energy resolution and the detection efficiency $\varepsilon(E_{\rm rec})$. The finite detector resolution smears the true energy $\omega$ into a reconstructed energy $E_{\rm rec}$, modeled by a Gaussian $\mathcal{G}(\omega) = \mathcal{G}(\omega, E_{\rm rec},\sigma_E)$ of mean $\omega$ and width $\sigma_E$.
The number of accepted signal events in the reconstructed $i$th energy bin is obtained by integrating the observable spectrum over the bin boundaries and multiplying by the exposure time
\begin{equation}\label{expected_photons}
N_{\gamma}
    =
    T \int d\omega  d\Omega   \frac{d^2R}{d\omega d\Omega}   
    \int_{E_i^{-}}^{E_i^{+}} dE_{\rm rec} \  \varepsilon(E_{\rm rec}) \  \mathcal{G}(\omega).
\end{equation}

\begin{figure}
    \includegraphics[width=\linewidth]{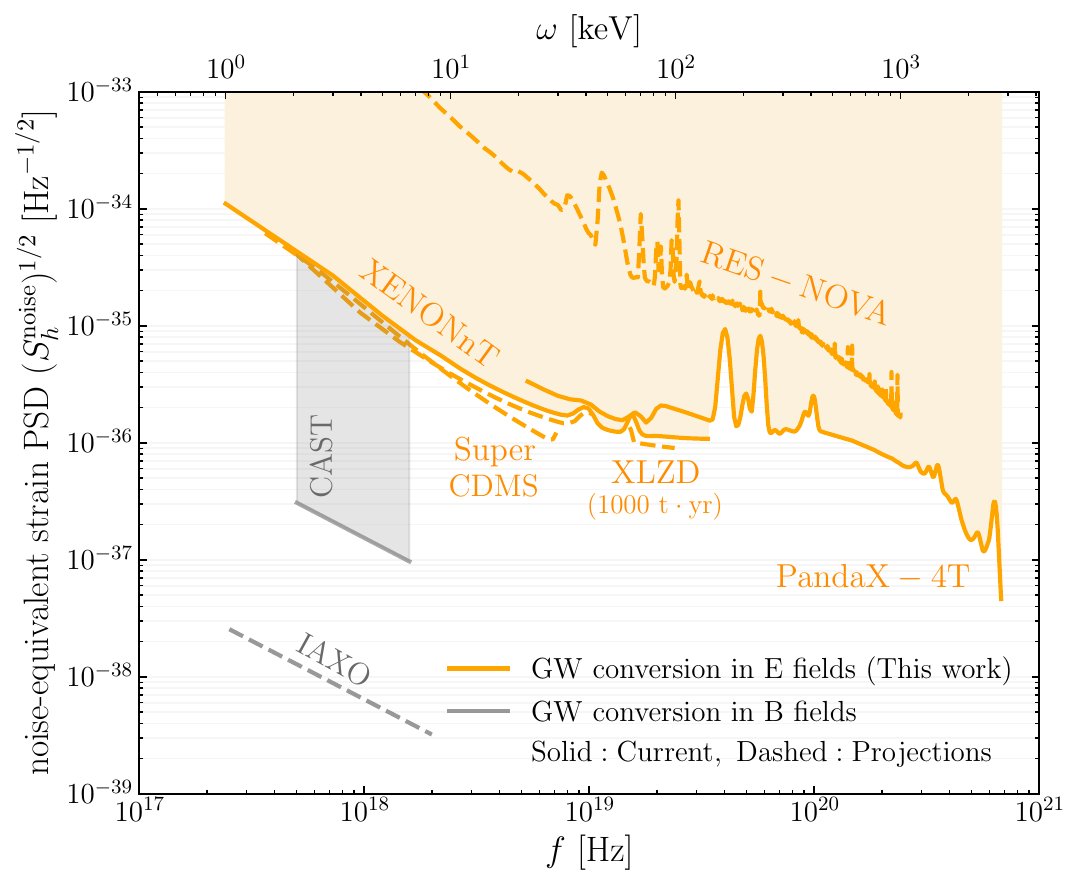} \hfill
    
    \caption{Noise-equivalent strain $(S_{h}^{\rm noise})^{1/2}$  of an isotropic GW signal for the indicated experiments. 
    We include existing and projected results from CAST \cite{CAST:2017uph} and IAXO \cite{IAXO:2019mpb}, respectively.
}\label{fig:our_sensitivities_bounds}
\end{figure}

For this calculation, we employ the numerical and analytical parameterizations of the relativistic Hartree--Fock (RHF) atomic form factors, see~\cite{Abe:2020mcs, Brown2006Intensity} and references therein. While this approach benefits from well-characterized detector responses, the main uncertainties arise 
from the treatment of the atomic form factors and the signal acceptances at MeV energies \cite{PandaX:2022kwg,PandaX-4T:2025jel}. See the SM for details.

\textbf{Noise-equivalent strain and upper bounds.} 
We can now compare the reach of DM direct detection experiments with other GW searches, by computing the noise-equivalent strain power spectral density $S_h^{\rm noise}(f)$ which characterizes the detector noise relative to its response to a GW signal with spectral density $S_h(f)$ \cite{Aggarwal:2025noe}. 
For photon counting experiments, 
it can be expressed in terms 
of the  noise and signal number spectral densities $(S_{N,\rm noise}\,,S_{N,\rm signal})$, whose integrals over a frequency interval give the corresponding number of noise  and signal events  $(N_{\gamma, \rm noise}\,,N_{\gamma})$. 
Taking $S_h(f)$ to be locally constant over the $i$th bin, we obtain the noise-equivalent strain directly from the counts ratio as \cite{Aggarwal:2025noe}
\begin{equation}\label{sh_noise_formula}
    S_h^{\rm noise} = S_h(f) \frac{S_{N,\rm noise}(f)}{S_{N, \rm signal}(f)} = S_h(f) \frac{N_{\gamma,\rm noise}}{N_{\gamma}},
\end{equation}
where $N_{\gamma, \rm noise}$ is usually referred to as background~\cite{Aggarwal:2025noe,CAST:2017uph, Ejlli:2019bqj}. We apply this to XENONnT \cite{XENON:2022ltv, XENON:2024mlv} and PandaX-4T \cite{PandaX:2025tls,PandaX:2024sds}, using the background models reported by the collaborations over the energy ranges $[1,140]$ and $[20,2800]$ keV, respectively. Assuming an isotropic GW signal, the resulting noise-equivalent strains, calculated bin-wise and plotted at the corresponding bin centers, are shown as orange lines in Fig.~\ref{fig:our_sensitivities_bounds}. These results must be compared against the sensitivity reached by the CAST axion helioscope (gray), through the Gertsenshtein effect in a $9$ Tesla magnet \cite{CAST:2017uph}. XENONnT and PandaX-4T have achieved remarkably low backgrounds, being currently the most sensitive experiments worldwide except in the 2-7 keV range, where the larger CAST rate of GW-to-photon conversion sets the strongest limit \cite{Ejlli:2019bqj}. 
Likewise, we show the expected sensitivity for the next generation XLZD, adopting their low-background model that accounts only for intrinsic xenon decays, residual radioactive contamination, and solar neutrino-electron scattering \cite{XLZD:2024nsu, Aalbers:2024qqb}. Increasing the exposure alone, as in the projected 1000 tonne-year, does not improve the sensitivity, because signal and background counts in Eq.~\eqref{sh_noise_formula} scale with it. For comparison, we also add projections for the future axion helioscope IAXO \cite{Ejlli:2019bqj}. 

\begin{figure}
    
    \includegraphics[width=\linewidth]{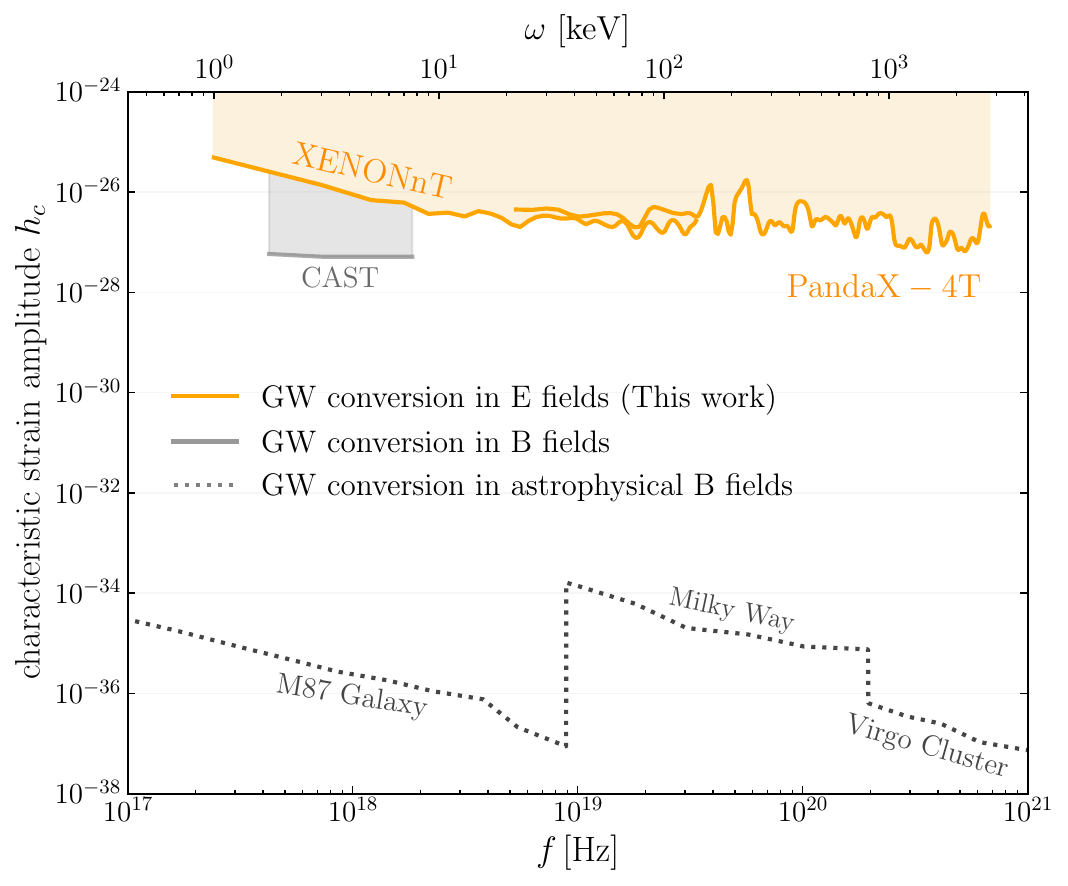}
    \caption{Upper bounds at $90\%$ C.L. on the characteristic strain of an isotropic GW signal from the laboratory experiments of Fig.~\ref{fig:our_sensitivities_bounds}.
    The leading astrophysical constraints are obtained from GW-to-photon conversion in the magnetic fields of the Milky Way \cite{Lella:2024dus}, M87 galaxy \cite{Gupta:2026scx} and the Virgo cluster \cite{Lecce:2026cqo}, under the same hypothesis of an isotropic signal. These bounds do not apply to localized sources.
    }\label{fig:hc}
\end{figure}

Additionally, using a binned Poisson likelihood-ratio, we derive upper bounds on the characteristic strain amplitude, $h_c(f)=\sqrt{fS_h(f)}$, at $90 \%$ confidence level. For XENONnT and PandaX-4T the observed electronic-recoil spectra are consistent with their background models, with no statistically significant excesses reported. This agreement allows us to place the laboratory bounds as shown in Fig.~\ref{fig:hc}. For XLZD instead, we adopt an Asimov data-set, in which the observed counts are set equal to those predicted by the background model mentioned before, allowing us to estimate the median expected upper bound. As expected from the inverse fourth-root scaling of $h_c$ with the exposure, the projected bound improves modestly over the current constraints.
In the background-dominated limit, the sensitivity can also be estimated using the
signal-to-noise ratio (SNR)~\cite{Aggarwal:2025noe},
which, for
Poisson photon counting, is approximately
$N_\gamma/\sqrt{N_{\gamma,\rm noise}}$.
Equivalently, in the same limit, the statistical significance can be
obtained from the square root of the likelihood-ratio
test statistic~\cite{Hari:2026qyt,Cowan:2010js}.

We remark that tonne-scale xenon DM detectors are now reaching
irreducible background levels, as demonstrated by the recent
observation of solar $pp$ neutrinos through neutrino-electron
scattering~\cite{XENON:2026rbz,PandaX:2026qdp}.
Consequently, further improvements in sensitivity would require much longer observation times.

\textbf{Gravitational wave conversion in crystals.}
We now consider the  conversion of GWs in crystal targets.
Their periodic structure induces a periodic electric field, so that the incident GW undergoes coherent scattering. If $\textbf{G}$ denotes the reciprocal-lattice vectors that label the corresponding Fourier components,  the conversion amplitudes from different unit
cells add constructively, whenever the emitted X-rays satisfy the von Laue
condition, $\mathbf{q}=\mathbf{G}$. Concretely, 
for monoatomic crystals, such as germanium, the rate is
\begin{equation}\label{event_rate_crystals}
    \frac{d^2R}{d\omega d\Omega }
    = 
    \frac{d\Phi}{d\omega} \frac{(2\pi)^3V}{v_c^2}
\sum_{\mathbf G}
\delta^{(3)}(\mathbf q-\mathbf G)
|S(\mathbf G)|^2
\frac{d\sigma}{d\Omega}\,,
\end{equation}
where $v_c$ and $V$ denote the unit-cell and total volume, and $S(\textbf{G})$ is the crystal structure function~\cite{Creswick:1997pg}. Eq.~\eqref{event_rate_crystals} is a central result of this Letter, showing that, rather than converting independently on individual atoms, the electromagnetic radiation generated throughout the crystal interferes coherently. In the SM, we derive this using the effective-current method formalism~\cite{Domcke:2022rgu}, and discuss its 
generalization  to other crystals. 
This derivation reveals a close connection with
two well-established phenomena: Bragg diffraction of
X-rays and inverse Primakoff conversion of axions in
crystals. In both cases, the coherent scattering rate
takes the form of Eq.~\eqref{event_rate_crystals},
allowing us to adapt established techniques to GW
searches.

For conventional X-ray diffraction,
$d\sigma/d\Omega$ is given by the Thomson scattering
cross section. The analogy highlights a distinctive
feature of crystalline GW detectors: unlike in gases
and liquids, the conversion rate depends on the
incident direction $\hat{\mathbf{k}}$, since the
Bragg condition selects specific orientations
relative to the lattice~\cite{Creswick:1997pg}.
This directional sensitivity is particularly
relevant for localized GW sources and opens the
possibility of adapting crystallographic methods
to GW astronomy. For instance, Bragg's method
uses crystal rotation to select diffraction
directions at a fixed frequency, whereas Laue's
method exploits the frequency dependence of
diffraction in a fixed crystal exposed to
broadband radiation~\cite{LandauEDCM}. Despite the considerable experimental challenges, these approaches could, in principle,
provide information on the direction, spectrum, and even the polarization of the incident GWs. 

Similarly, Eq.~\eqref{event_rate_crystals}
describes inverse Primakoff conversion in crystals
upon replacing the GW cross section,
Eq.~\eqref{eq:GWs}, with the axion cross section,
Eq.~\eqref{eq:axions}.
We can therefore build on established results
for crystalline axion detectors
~\cite{Buchmuller:1989rb,Paschos:1993yf,Creswick:1997pg},
adapting solar axion search techniques to GWs while accounting for differences
in the incident flux and angular distribution.

For the Ge crystals of SuperCDMS~\cite{SNOLAB:2025vfr}, the photon produced by GW conversion can be absorbed in the 25 kg crystal, generating phonons --either directly or from electron-hole pairs-- that are eventually collected by superconducting transition edge sensors, allowing the reconstruction of the deposited energy. The same logic can be applied to more complex crystals,
such as those used in RES-NOVA, a tonne-scale experiment
employing cryogenic PbWO$_4$ crystals~\cite{RES-NOVACollaboration:2025stq}.
In this detector, photons produced by GW conversion are absorbed
in the crystal, depositing energy as heat and producing a measurable
temperature increase, in contrast to the phonon signals measured
by SuperCDMS. In such a case, Eq.~\eqref{event_rate_crystals}
must be generalized to PbWO$_4
$ crystals. While this remains under development for the coherent Primakoff conversion~\cite{Cebrian:1998mu, Dent:2023gzl}, in a recent solar axion analysis~\cite{Alloni:2026jgy},
the RES-NOVA collaboration has
treated the crystal as a collection of independent Pb, W, and O atoms,
assuming incoherent conversion. We adopt the same approximation to estimate the sensitivity of RES-NOVA to GW signals, employing the background model provided by the RES-NOVA collaboration, which extends up to 1 MeV.

Using the statistical methods described above, and assuming a stochastic isotropic GW background for simplicity, we estimate the projected $S_h^{\rm noise}$ for both experiments, and show them in Fig.~\ref{fig:our_sensitivities_bounds}. For SuperCDMS, we assume a background-free experiment~\cite{Dent:2023gzl}, with a one-event counting threshold, following the single-photon criterion in Ref.~\cite{Aggarwal:2025noe}. This explains its competitive results relative to the tonne-scale detectors, despite its considerably lower exposure and target mass. On the other hand, the noise-equivalent strain of RES-NOVA is weaker due to its background level, roughly $10^4$ higher than that of Xe detectors. 
The corresponding bounds on $h_c$ are surpassed by XENONnT and PandaX-4T.

\textbf{Discussion and outlook.}
In this Letter, we propose a new avenue for laboratory searches for GWs across a broad high frequency range, exploiting GW-to-photon conversion
in atomic electric fields to repurpose existing and future DM direct detection
experiments as GW detectors. This mechanism provides an
alternative to the Gertsenshtein effect in magnetic fields.
We consider conversion in gaseous and liquid detectors, as well
as Bragg-enhanced conversion in crystalline targets.
The large exposures of tonne-scale liquid detectors, such as
XENON and PandaX, yield world-leading laboratory constraints
on GWs in the X-ray band. 

Our analysis of GW conversion in crystals is based on
Eq.~\eqref{event_rate_crystals}, which predicts a Bragg-like
enhancement but neglects photon absorption and assumes
coherent contributions from the entire crystal. In realistic detectors, nevertheless, photon absorption limits the propagation length of the emitted radiation, reducing the effective volume over which coherent conversion can occur.  As demonstrated in studies of the inverse Primakoff effect~\cite{Dent:2023gzl},
dynamical diffraction effects, particularly anomalous transmission (the Borrmann effect), can partially mitigate this suppression under suitable Bragg conditions. A computation of these effects for GWs   will be done elsewhere.

Future liquid-argon experiments,
such as DarkSide-20k~\cite{DarkSide-20k:2024yfq} and
ARGO~\cite{Seth:2026nch}, as well as the new generation of DM NaI(Tl) crystal detectors, such as SABRE~\cite{SABRE:2022twu} and COSINE-1T~\cite{Ko:2022pmu}, offer further opportunities to search for GWs through this mechanism.

Our results must be compared against existing constraints on stochastic isotropic GW signals in the X-ray band. These are derived from GW-to-photon conversion in astrophysical magnetic fields, with the current leading constraints shown in Fig.~\ref{fig:hc}. For a recent comprehensive review and earlier references, see~\cite{Aggarwal:2025noe}. Note that 
these bounds depend on the modeling of these astrophysical environments and do not apply or weaken significantly for GW signals arriving from particular directions. Conversely, depending on the source, the Bragg condition may enhance the conversion for such signals, due to crystals' directional sensitivity, potentially leading to stronger constraints. The derivation of limits for this case is left as future work.

Interestingly, GW–electromagnetic conversions in electric fields may also occur in astrophysical environments, potentially leading to strong constraints as in the case of the Gertsenshtein effect in magnetic fields. In particular, the crystallized interiors of white dwarfs contain carbon and oxygen nuclei arranged in a Coulomb lattice, producing strong microscopic electric fields. These fields could, in principle, mediate the conversion of GWs into electromagnetic excitations, providing a natural astrophysical counterpart to the laboratory mechanism considered here. The efficiency of this process, the effects of electron screening and plasma dispersion, and the subsequent propagation and absorption of the generated electromagnetic radiation remain open questions that we will investigate in a separate publication.

Fig.~\ref{fig:hc} shows that current laboratory
searches reach characteristic strain sensitivities of
$h_c\sim 10^{-26}$--$10^{-27}$ at
$f\sim 10^{18}$--$10^{20}\,\mathrm{Hz}$, for isotropic GWs.
Whether these sensitivities can probe astrophysical or
cosmological GW signals in the X-ray band remains uncertain.
Indeed, despite recent progress in understanding GW emission
at these frequencies, predicted signals from the
Sun~\cite{Weinberg:1965nx,Garcia-Cely:2024ujr},
supernovae~\cite{Xu:2026tlo} and other astrophysical systems~\cite{Matsuo:2026lvo}  remain many orders of
magnitude below current experimental reach.
Determining whether this gap can be narrowed will require
further advances in experimental sensitivity and our
understanding of high-frequency GW sources.

\paragraph{Acknowledgements.}
We thank Yifan Chen, Valerie Domcke, Igor Irastorza, Andreas Ringwald, Isaak Stomberg and Laura Trombetta for insightful discussions. We thank the RES-NOVA collaboration for making their background model available to us.
G.L. is supported by the INFN Cabibbo Fellowship, call 2025. C.G.C. and P.F. are supported by a Ramón y Cajal contract with Ref.~RYC2020-029248-I, the Spanish National Grants PID2022-137268NA-C55 and PID2025-171343NB-C55 as well as Generalitat Valenciana through the grant CIPROM/22/69. P.F. is also supported through the GenT Excellence Program (CIESGT2024-007). P.F. acknowledges the Theoretical Phenomenology Visiting \href{https://theory.lnf.infn.it/events/lnf-theory-institute/}{Institute at the Laboratori Nazionali di Frascati} for hospitality during the early stage of the project.  We thank the Galileo Galilei Institute for Theoretical Physics for its hospitality during the workshop “Listening to the Cosmos: New Frontiers in Gravitational Wave Physics”, where some of the results of this work were presented \cite{GarciaCely:GGI2026}.

\bibliographystyle{utphys-modified}
\bibliography{ref}

\clearpage

\onecolumngrid

\setcounter{secnumdepth}{2}

\makeatletter
\ltx@footnote@pop
\renewcommand{\thempfn}{\arabic{footnote}}
\makeatother

\setcounter{footnote}{0}

\clearpage
\onecolumngrid
\begin{center}
  \textbf{\large SUPPLEMENTAL MATERIAL \\[.2cm]
  ``Dark Matter Direct-Detection Experiments as Gravitational-Wave Telescopes at X-Ray Frequencies''}\\[.2cm]
  \vspace{0.05in}
  {Pablo Figueroa, Camilo Garc\'ia-Cely, and Giacomo Landini}
\end{center}

\twocolumngrid
\setcounter{equation}{0}
\setcounter{figure}{0}
\setcounter{table}{0}
\setcounter{section}{0}
\setcounter{page}{1}
\makeatletter
\renewcommand{\theequation}{S\arabic{equation}}
\renewcommand{\thefigure}{S\arabic{figure}}
\renewcommand{\thetable}{S\arabic{table}}
\makeatother

\onecolumngrid

This Supplemental Material provides detailed derivations and extended discussions of the results presented in the main text. Appendix~\ref{app:Maxwell} discusses axion and GW electrodynamics for atomic electric fields.
Appendix~\ref{app:generalized-diffraction} derives cross sections and event rates for GW-to-photon conversion in liquids, gases, and crystal targets, together with a discussion of the role of the lattice for coherent Bragg conversions. Finally, Appendix~\ref{app:dd} describes the experimental inputs used in our analyses.

\section{Axion and Gravitational-wave electrodynamics}
\label{app:Maxwell}


The electromagnetic response generated when an
axion field or a GW interacts with an external background
field can be described by modified Maxwell equations.  These equations may be
written in the standard form, with the new physics encoded in an effective
charge and current. For monochromatic fields with time dependence
$e^{-i\omega t}$, the induced electromagnetic fields satisfy
\begin{align}
 \boldsymbol{\nabla}\cdot\mathbf E_{\rm ind}
 &=
 \rho_{\rm eff},
 \nonumber\\
 \boldsymbol{\nabla}\cdot\mathbf B_{\rm ind}
 &=
 0,
 \nonumber\\
 \boldsymbol{\nabla}\times\mathbf E_{\rm ind}
 -i\omega\mathbf B_{\rm ind}
 &=
 0,
 \nonumber\\
 \boldsymbol{\nabla}\times\mathbf B_{\rm ind}
 +i\omega\mathbf E_{\rm ind}
 &=
 \mathbf j_{\rm eff}.
 \label{eq:Maxwell-jeff}
\end{align}

The effective current and charge  for axions and GWs may be
expressed in terms of an effective polarization $\mathbf P$ and magnetization $\mathbf M$ as follows 
\begin{equation}
 \rho_{\rm eff}
 =
 -\boldsymbol{\nabla}\cdot\mathbf P,
 \qquad
 \mathbf j_{\rm eff}
 =
 -i\omega\mathbf P
 +\boldsymbol{\nabla}\times\mathbf M.
 \label{eq:PandM}
\end{equation}
Let us discuss each case separately.

\begin{itemize}
\item For an axion, the interaction
$\mathcal L_{a\gamma}
=-(g_{a\gamma\gamma}/4)aF_{\mu\nu}\widetilde F^{\mu\nu}$
modifies Maxwell's equations through the effective sources
\begin{equation}
 \rho_{\rm eff}
 =
 -g_{a\gamma\gamma}\boldsymbol{\nabla}a\cdot\mathbf B_0,
 \qquad
 \mathbf j_{\rm eff}
 =
 g_{a\gamma\gamma}
 \left(
  \dot a\,\mathbf B_0
  +
  \boldsymbol{\nabla}a\times\mathbf E_0
 \right).
\end{equation}
Comparing these expressions with Eq.~\eqref{eq:PandM} identifies~\cite{McAllister:2018ndu,Tobar:2018arx,Ouellet:2018nfr}
\begin{equation}
 \mathbf P
 =
 g_{a\gamma\gamma}a\,\mathbf B_0,
 \qquad
 \mathbf M
 =
 g_{a\gamma\gamma}a\,\mathbf E_0.
\end{equation}

This is the polarization--magnetization description of
inverse-Primakoff conversion. 

\item For a GW, the effective electromagnetic source is
obtained by expanding Maxwell theory to first order in
$g_{\mu\nu}=\eta_{\mu\nu}+h_{\mu\nu}$. In the transverse-traceless frame,
the result may be organized as an effective polarization and magnetization
\cite{Domcke:2022rgu},
\begin{equation}
 P_i
 =
 -h_{ij}(E_0)_j,
 \qquad
 M_i
 =
 -h_{ij}(B_0)_j.
\end{equation}
These terms describe the linear modulation of the background electromagnetic
field by the metric perturbation. 
This is the polarization-magnetization description of inverse-Gertsenshtein
conversion.

\end{itemize}

${\mathbf P}$ and ${\mathbf M}$ are proportional to the background electromagnetic fields, ${\mathbf E}_0(\mathbf x)$ and ${\mathbf B}_0(\mathbf x)$. We only consider static electric fields so that 
\begin{align}
{\mathbf B}_0(\mathbf x) =0\,,&&\text{and}&&
{\mathbf E}_0(\mathbf x)
=
\frac{1}{(2\pi)^3}\int d^3q \,\widetilde{\mathbf E}_0(\mathbf q) e^{i\mathbf q\cdot\mathbf x} \,.
\end{align}
According to Gauss's law 
\begin{align}
\widetilde{\mathbf E}_0(\mathbf q)
= -
ie\frac{\mathbf q}{q^2}F(\mathbf q)
\,,
&&
\text{with}
&&
F(\mathbf q)
\equiv
\frac{1}{e}\int d^3x\,
\rho(\mathbf x)e^{-i\mathbf q\cdot\mathbf x} \,,
\label{eq:Etilde}
\end{align}
where $\rho(\mathbf{x})$ is the external electric charge density. Note that this is a physical quantity describing actual electric charges, in contrast to $\rho_\text{eff}$, which is a mathematically convenient description of the effect of the axion or the GWs.

\section{\bf Cross sections and event rates}
\label{app:generalized-diffraction}

 In the radiation zone, the fields that solve Maxwell's Eqs.~\eqref{eq:Maxwell-jeff} are given by\footnote{This is a standard formula. In more detail, we take the curl of Faraday's
law and use Amp\`ere's law to eliminate $\mathbf B_{\rm ind}$. This gives
\begin{equation}
 \boldsymbol{\nabla}\times
 \boldsymbol{\nabla}\times\mathbf E_{\rm ind}
 -\omega^2\mathbf E_{\rm ind}
 =
 i\omega\mathbf j_{\rm eff}.
 \label{eq:waveEq-jeff}
\end{equation}
Using
$\boldsymbol{\nabla}\times\boldsymbol{\nabla}\times\mathbf E_{\rm ind}
=
-\boldsymbol{\nabla}^2\mathbf E_{\rm ind}
+\boldsymbol{\nabla}
(\boldsymbol{\nabla}\cdot\mathbf E_{\rm ind})$
and Gauss's law, we obtain
\begin{equation}
 -\left(
  \boldsymbol{\nabla}^2+\omega^2
 \right)
 \mathbf E_{\rm ind}
 =
 i\omega\mathbf j_{\rm eff}
 -\boldsymbol{\nabla}\rho_{\rm eff}
 =
 i\omega\mathbf j_{\rm eff}
 +\frac{i}{\omega}
 \boldsymbol{\nabla}
 \bigl(
  \boldsymbol{\nabla}\cdot\mathbf j_{\rm eff}
 \bigr).
 \label{eq:Helmholtz-jeff-current}
\end{equation}
Here, in the second equality, we used the continuity equation,
$\rho_{\rm eff}
=-(i/\omega)\boldsymbol{\nabla}\cdot\mathbf j_{\rm eff}$.
Each Cartesian component in
Eq.~\eqref{eq:Helmholtz-jeff-current} satisfies an inhomogeneous Helmholtz
equation. Introducing the corresponding outgoing Green function,
\begin{equation}
 \left(
  \boldsymbol{\nabla}^2+\omega^2
 \right)
 G_\omega(\mathbf x-\mathbf x')
 =
 -\delta^{(3)}(\mathbf x-\mathbf x'),
 \qquad
 G_\omega(\mathbf x-\mathbf x')
 =
 \frac{e^{i\omega|\mathbf x-\mathbf x'|}}
 {4\pi|\mathbf x-\mathbf x'|},
 \label{eq:green-jefe}
\end{equation}
the induced field is
\begin{align}
 \mathbf E_{\rm ind}(\mathbf x)
 &=
 i\int d^3x'\,
 G_\omega(\mathbf x-\mathbf x')
 \left[
  \omega\mathbf j_{\rm eff}(\mathbf x')
  +\frac{1}{\omega}
  \boldsymbol{\nabla}'
  \bigl(
   \boldsymbol{\nabla}'\cdot\mathbf j_{\rm eff}(\mathbf x')
  \bigr)
 \right].
 \label{eq:Eind-Green-jeff}
\end{align}
In the radiation zone, where $\mathbf{x}=r\hat{\mathbf{k}}’$ and $r\gg|\mathbf{x}’|$, we have
$|\mathbf{x}-\mathbf{x}’|\simeq r-\hat{\mathbf{k}}’\cdot\mathbf{x}’$.
Consequently, the outgoing Green function reduces to
\begin{equation}
G_\omega(\mathbf{x}-\mathbf{x}’)
\simeq
\frac{e^{i\omega r}}{4\pi r}
e^{-i\mathbf{k}’\cdot\mathbf{x}’},
\qquad
\mathbf{k}’=\omega\hat{\mathbf{k}}’,
\end{equation}
where we have retained the leading contribution in $1/r$ while keeping the dependence on the source position $\mathbf{x}’$ in the phase.
Substituting this expression into Eq.~\eqref{eq:Eind-Green-jeff} gives Eq.~\eqref{eq:Eind-jeff}.
}

\begin{align}
 \mathbf E_{\rm ind}(\mathbf x)
=
 \frac{i\omega e^{i\omega r}}{4\pi r}
 \left[
  \widetilde{\mathbf j}_{\rm eff}(\mathbf k')
  -
  \hat{\mathbf k}'
  \bigl(
   \hat{\mathbf k}'\cdot\widetilde{\mathbf j}_{\rm eff}(\mathbf k')
  \bigr)
 \right]\,,
&& \text{and} &&
 \mathbf B_{\rm ind} (\mathbf x)
=\hat{\mathbf k}'\times\mathbf E_{\rm ind} (\mathbf x)\,.
 \label{eq:Eind-jeff}
\end{align}
Here, $\hat{\mathbf k}' \equiv\mathbf x/r$, with $r$ much larger than the spatial
extent of the source. 
As the complex fields\footnote{Throughout we are adopting the usual convention that actual physical fields are given by the real part of the indicated complex fields.} are assumed to have a time dependence $e^{-i\omega t}$, the energy flux associated with these fields is given by the time-averaged
Poynting vector as
\begin{align}
 \langle\mathbf S_{\rm rad}\rangle
=\frac{1}{2} \operatorname{Re}
(\mathbf E_{\rm ind}\times\mathbf B_{\rm ind}^{*}) \equiv \hbar \omega \frac{1}{r^2} \frac{d R}{d\Omega} \hat{\mathbf{k}}'  ,
\end{align}
where in the second equality we write the flux in terms of the event rate, or more precisely, the photon number per unit time per unit area, $d R/r^2 \,d\Omega$, in the direction of the solid angle $d\Omega$ associated with the outgoing direction $\hat{\mathbf{k}}'$.  We make $\hbar$ explicit to emphasize that each emitted photon carries an energy $\hbar\omega$.
Using Eqs.~\eqref{eq:Eind-jeff} 
\begin{align}
 \frac{d R}{d\Omega} &=    \frac{\omega }{32\pi^2}\left|
   \widetilde{\mathbf j}_{\rm eff}(\mathbf k')
  -
  \hat{\mathbf k}'
  \bigl(
   \hat{\mathbf k}'\cdot\widetilde{\mathbf j}_{\rm eff}(\mathbf k')
  \bigr)\right|^2\,.
  \label{eq:dRdOmegajeff0}
\end{align}
This can be cast in a more convenient expression by noting that the
expression in the brackets is
transverse to $\hat{\mathbf k}'$. Therefore, it may be expanded in the
photon helicity basis $\lambda=\pm1$

\begin{equation}
\boldsymbol{\epsilon}_{\pm}(\mathbf k')
=
\frac{1}{\sqrt{2}}
\begin{pmatrix}
\mp\cos\theta\cos\phi+i\sin\phi\\
\mp\cos\theta\sin\phi-i\cos\phi\\
\pm\sin\theta
\end{pmatrix},
\qquad \text{where} \qquad
\hat{\mathbf k}'
=
\begin{pmatrix}
\sin\theta\cos\phi\\
\sin\theta\sin\phi\\
\cos\theta
\end{pmatrix}.
\label{eq:photon-helicity-vectors}
\end{equation}
They satisfy
$\hat{\mathbf k}'\cdot\boldsymbol{\epsilon}_{\pm}(\mathbf k')=0$ and
$\boldsymbol{\epsilon}_{\lambda}^{*}(\mathbf k')\cdot
\boldsymbol{\epsilon}_{\lambda'}(\mathbf k')=\delta_{\lambda\lambda'}$. Exploiting this, it is straightforward to cast Eq.~\eqref{eq:dRdOmegajeff0} as
\begin{align}
 \frac{d R}{d\Omega} &=    \frac{\omega }{32\pi^2}\sum_{\lambda=\pm1}\left|
\boldsymbol{\epsilon}_\lambda^{*} (\mathbf k')\cdot  \widetilde{\mathbf j}_{\rm eff}(\mathbf k')
  \right|^2\,.
  \label{eq:dRdOmegajeff}
\end{align}

Then, Eq.~\eqref{eq:dRdOmegajeff} reads 
\begin{equation}
\boxed{
\frac{dR}{d\Omega}  = \frac{\omega^3}{32\pi^2 }
 \sum_{\lambda=\pm1}
 \left|
  \boldsymbol{\epsilon}_{\lambda}^{*}(\mathbf k')\cdot 
  \bigl(
    \widetilde{\mathbf P}(\mathbf k')
   -\hat{\mathbf k}'\times \widetilde{\mathbf M}(\mathbf k')
  \bigr)
 \right|^2\,
 } 
\label{eq:localized-field-master}
\end{equation}

This is a central equation in this work. The corresponding cross section can be found
dividing by the incident monochromatic flux, $\Phi$, as explained after Eq.~(3) of the main text

\begin{equation}
\frac{d\sigma}{d\Omega}= \frac{1}{\Phi}\frac{dR}{d\Omega} \,.
\label{eq:cross}
\end{equation}

%
%
%

\subsection{Conversion in the field of individual atoms}\label{app:A}


%
%
%

%


\begin{table*}[t]
\centering
\renewcommand{\arraystretch}{1.45}
\begin{tabular}{c|c|c|c|c}
\hline\hline
&&&\\[-0.3cm]
&Incident field
&
$\mathbf P(t, \mathbf x)$
&
$\mathbf M(t, \mathbf x)$
&
$\displaystyle \frac{d\sigma}{d\Omega}$
\\[0.35cm]
\hline
&&&\\[-0.3cm]
Relativistic axion&
$\displaystyle
a(t,\mathbf x)
=
 a_0\,e^{i(\mathbf k\cdot\mathbf x-\omega t)}
$
&
$0$
&
$\displaystyle
g_{a\gamma\gamma}a (t, \mathbf x)\,\mathbf E_0
$
&
$\displaystyle
\frac{\alpha\,g_{a\gamma\gamma}^2}{16\pi}
\cot^2\frac{\theta}{2}\,
|F(\mathbf{q})|^2\
$
\\[0.35cm]
GW (fixed helicity $\Lambda$)& 
$\displaystyle
h_{ij}(t,\mathbf x)
=
h_0
\epsilon_{\Lambda}^{ij}(\mathbf k)
e^{i\mathbf k\cdot\mathbf x-i\omega t}
$
&
$\displaystyle
-h_{ij}(t,\mathbf x)(E_0)_j
$
&
$0$
&
$\displaystyle
\frac{1}{2}\, \alpha G \, \cot^2\!\frac{\theta}{2} \left(1+\cos^2\theta\right) |F(\textbf{q})|^2
$
\\[0.35cm]
GW ($+$ polarization)& 
$\displaystyle
h_{ij}(t,\mathbf x)
=
h_0
\epsilon_{+}^{ij}(\mathbf k)
e^{i\mathbf k\cdot\mathbf x-i\omega t}
$
&
$\displaystyle
-h_{ij}(t,\mathbf x)(E_0)_j
$
&
$0$
&
$\displaystyle
\frac{1}{2}\, \alpha G \, \cot^2\!\frac{\theta}{2} \left(1+\cos^2\theta
-\cos4\phi\sin^2\theta\right) |F(\textbf{q})|^2
$
\\[0.35cm]
GW ($\times$ polarization)& 
$\displaystyle
h_{ij}(t,\mathbf x)
=
h_0
\epsilon_{\times}^{ij}(\mathbf k)
e^{i\mathbf k\cdot\mathbf x-i\omega t}
$
&
$\displaystyle
-h_{ij}(t,\mathbf x)(E_0)_j
$
&
$0$
&
$\displaystyle
\frac{1}{2}\, \alpha G \, \cot^2\!\frac{\theta}{2} \left(1+\cos^2\theta +\cos4\phi\sin^2\theta \right) |F(\textbf{q})|^2
$
\\[0.35cm]
\hline\hline
\end{tabular}
\caption{Effective polarization and magnetization, together with the
corresponding localized-field cross sections, whose form factor is determined by its electrostatic field as $
\widetilde{\mathbf E}_0(\mathbf q)
=
-ie \mathbf qF(\mathbf q)/q^2
$.}
\label{tab:PM-cross-sections}
\end{table*}


\begin{itemize}
%
\item {\bf Inverse Primakoff effect. }According to Table~\ref{tab:PM-cross-sections}, for an axion   $ \widetilde{\mathbf P}(\mathbf k')=0$ and  $ \widetilde{\mathbf M}(\mathbf k') =- i e  g_{a\gamma\gamma} a_0 e^{-i \omega t} F(\mathbf{q}) \mathbf{q} /q^2$. 

Note that the dependence on $\mathbf k'$ enters via $\mathbf{q}=\mathbf{k}-\mathbf{k'}  $ due to the combination of the external background field with the incoming wave vector. 
Then

\begin{eqnarray}
\rofoneatom &=&    \frac{\omega^5 g_{a\gamma\gamma}^2 |a_0|^2 e^2  }{32\pi^2 q^4}  |F(\mathbf q)|^2
 \sum_{\lambda=\pm1}
 \left|
  \boldsymbol{\epsilon}_{\lambda}^{*}(\mathbf k')\cdot 
  \hat{\mathbf k}'\times 
  \hat{\mathbf k}
 \right|^2\,.
\end{eqnarray}
If the incident axion wave vector $\mathbf k$ is taken along the $z$ axis so that
$\theta$ coincides with the angle between $\mathbf k$ and $\mathbf k'$, the polarization sum gives $\sin^2\theta$.
Taking $|\mathbf{q}|=2\omega\sin(\theta/2)$ and 
dividing by the incident flux of axions, 
$\Phi=\omega |a_0|^2/2$,  gives the axion cross section quoted in
Table~\ref{tab:PM-cross-sections}. This reproduces the standard inverse
Primakoff axion--photon conversion cross section, see, e.g.,~\cite{Raffelt:1985nk}.
\item {\bf Gertsenshtein effect in electric fields.} The incident metric perturbation can be expanded as
\begin{equation}
h_{ij}(t,\mathbf x)
=h_0
\epsilon_{\Lambda}^{ij}(\mathbf k)
e^{i\mathbf k\cdot\mathbf x-i\omega t}.
\end{equation}
Here, the polarization tensors describing two-helicity states are
\begin{equation}
\epsilon_{\pm2}^{ij}(\mathbf k)
=
\epsilon_\pm^i(\mathbf k)\,
\epsilon_\pm^j(\mathbf k),
\end{equation}
with $\epsilon_\pm^i(\mathbf k)$ the spin-one helicity vectors introduced
in Eq.~\eqref{eq:photon-helicity-vectors}.  The corresponding GW flux is~\cite{Maggiore:2007ulw}
\begin{equation}\label{GWflux}
\omega \Phi =\frac{1}{32\pi G} \langle \dot{h}_{\mu\nu} \dot{h}^{\mu\nu*} \rangle =\frac{\omega^2}{64 \pi G} h_0^2\,.
\end{equation}
Inserting
$P_i=-h_{ij}(E_0)_j$ and $M_i=0$ into
Eq.~\eqref{eq:localized-field-master} gives

\begin{eqnarray}
\rofoneatom &=&    \frac{\omega^3 e^2 h_0^2 }{32\pi^2 q^4}  |F(\mathbf q)|^2
 \sum_{\lambda=\pm1}
 \left|
  \epsilon_{\lambda i}(\mathbf k')^{*}
\epsilon_{\Lambda}^{ij}(\mathbf k) q_j
 \right|^2\,.
\end{eqnarray}
As above, the incident GW is taken to propagate along the
$z$ axis, so that $\theta$ in
Eq.~\eqref{eq:photon-helicity-vectors} is the angle between
$\mathbf k$ and $\mathbf k'$. Then, the indicated polarization sum gives $
\omega^2\sin^2\theta
\left(1+\cos^2\theta\right)/2$ for both $\Lambda$. As above,
$|\mathbf{q}|=2\omega\sin(\theta/2)$  and dividing by the flux $\Phi$ gives the cross sections
quoted in Table~\ref{tab:PM-cross-sections}. 
Similarly, we calculate the cross sections for the $+$ and $\times$ polarizations
\begin{align}
\epsilon_{+}^{ij}(\mathbf k)
=\frac{\epsilon_{+2}^{ij}(\mathbf k)+\epsilon_{-2}^{ij}(\mathbf k)}{\sqrt2}
\,,&&
\text{and}&&
\epsilon_{\cross}^{ij}(\mathbf k)
=\frac{\epsilon_{+2}^{ij}(\mathbf k)-\epsilon_{-2}^{ij}(\mathbf k)}{\sqrt2 i}
\,.
\end{align}
Averaging over the polarization of the incoming wave leads to the cross section reported in Eq.~(1) of the main text.
Apart from the overall normalization, the GW and axion conversion cross sections differ only by an additional factor $(1 + \cos^2 \theta)$ exhibiting similar angular dependences.
Although the present derivation is entirely classical, the resulting
cross section agrees with the QFT calculation obtained
for $\gamma+Z\rightarrow h+Z$,
originally studied in
Refs.~\cite{Voronov:1973kga,Galtsov:1974yu}
and recently summarized in Ref.~\cite{Garcia-Cely:2024ujr}.
\end{itemize}

\begin{figure}
    \centering
    \includegraphics[width=0.49\linewidth]{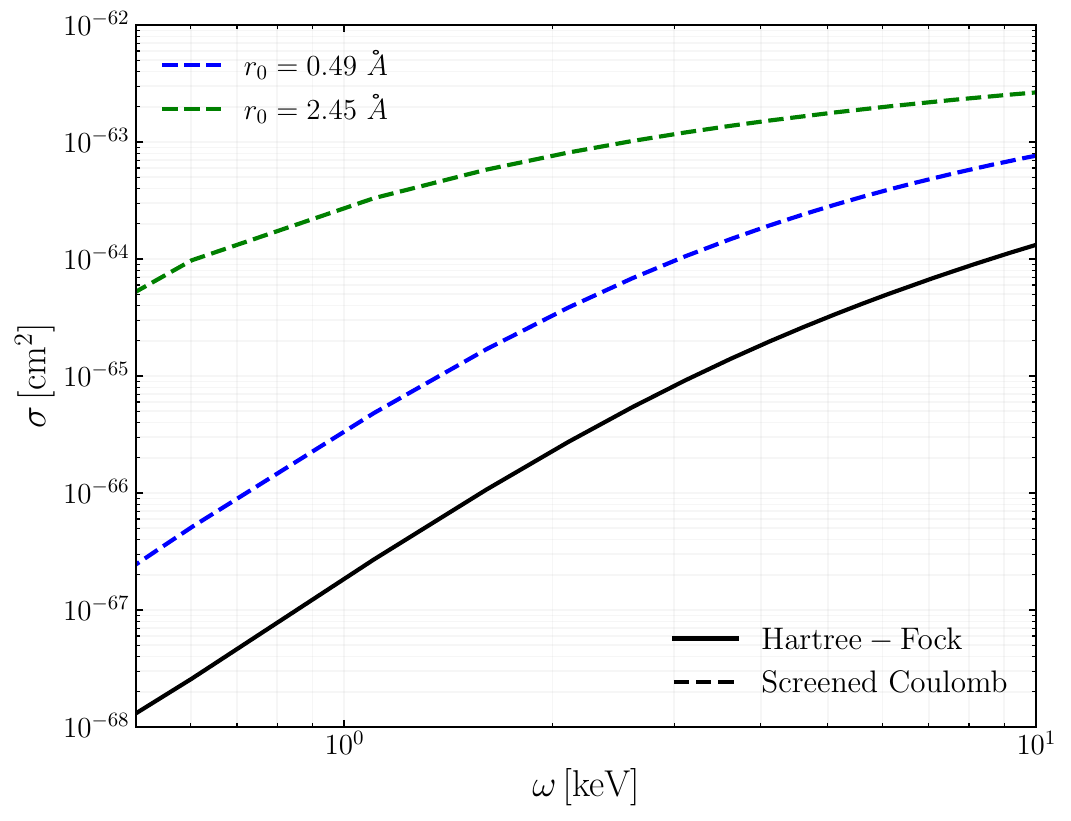}
    \includegraphics[width=0.49\linewidth]{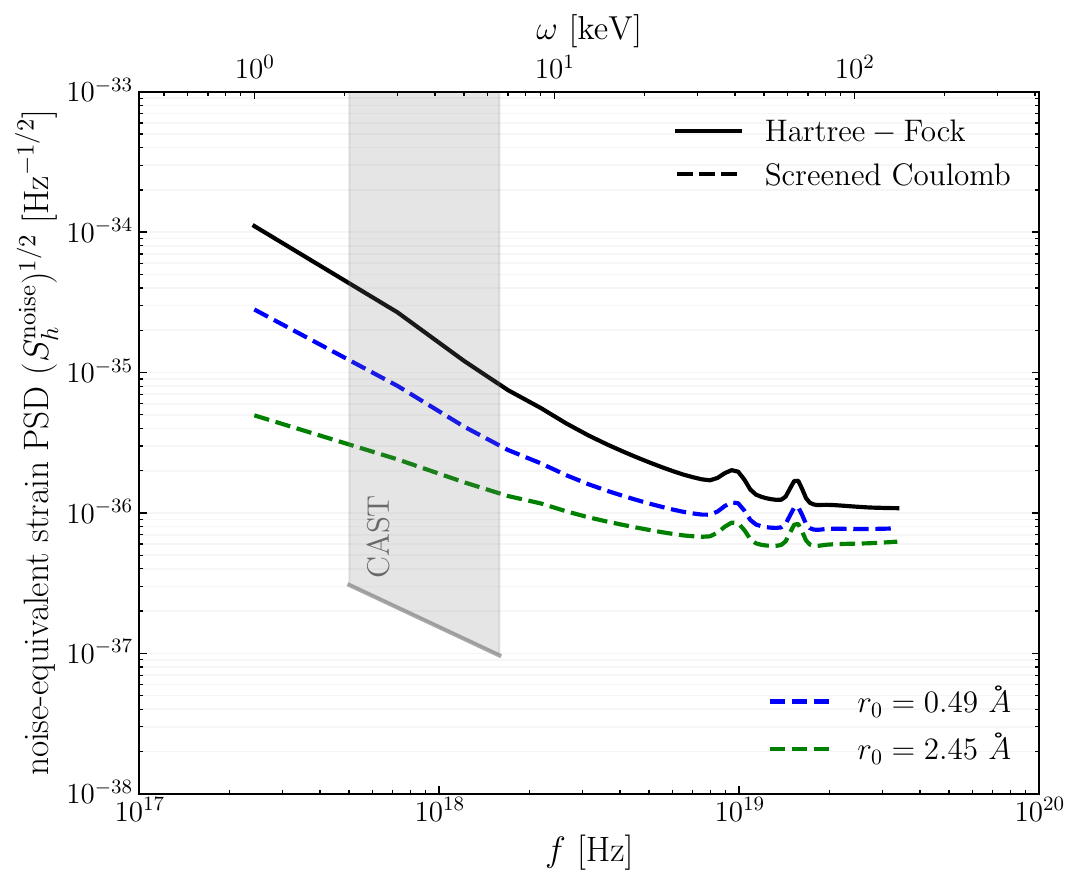}
    \caption{\textit{Left:} GW-to-photon conversion cross section for the relativistic Hartree-Fock (black solid) and screened Coulomb (color dashed) form factors. \textit{Right:} Noise-equivalent strain achieved by XENONnT for the different form factors.}
    \label{fig:form_factors}
\end{figure}

Throughout, we model individual atoms as a nucleus at rest
of atomic number $Z$ surrounded by an electron cloud with number
density $n_e(\mathbf{x})$. The corresponding atomic form factor is
$
F(\mathbf q) = Z - \widetilde{n}_e(\mathbf{q})$.
The choice of this form factor can significantly affect the conversion cross section~\cite{Abe:2020mcs}. To quantify its impact on our results, we compare the relativistic Hartree--Fock (RHF) approach, in which the electronic wave functions
are obtained using the RHF method, with the screened Coulomb (SC) approximation employed in earlier studies \cite{Dent:2020jhf}. 
The  form factors are
\begin{align}
    F_{\rm RHF}(\mathbf{q}) &\simeq
    Z - \sum_{i=1}^{4} a_i
    \exp\left[-b_i\left(\frac{|\mathbf{q}|}{4\pi}\right)^2\right]-c,
    \qquad
    F_{\rm SC}(\mathbf{q})=
    \frac{Z\mathbf{q}^2}{\mathbf{q}^2+r_0^{-2}}\,,
\end{align}
where the fitted parameters $(a_i,b_i,c)$ are taken
from Ref.~\cite{Abe:2020mcs}.
The resulting conversion cross sections and the corresponding
noise-equivalent strains are shown in Fig.~\ref{fig:form_factors}.
At low energies, the cross section scales as the square
of the atomic mean-square radius.
The RHF approach predicts a smaller mean-square radius
for xenon than the screened Coulomb approximation,
leading to a lower conversion cross section.
At higher energies, both form factors approach the
same asymptotic value, $Z$.
In the main text, we adopt the RHF approach, which yields
the more conservative sensitivity estimates.

\subsection{Incoherent conversion from several atoms: liquids and gases}\label{app:B}

We now extend the single-atom calculation to a macroscopic
detector containing $N$ atoms. In a gas or a liquid, the
atomic positions are not periodically ordered, and the
relative phases of the electromagnetic waves emitted by
different atoms generally fluctuate. Consequently, the
interference terms average out, and the total conversion
probability is obtained by summing the contributions from
individual atoms. For a target composed of identical atoms, the differential
event rate is therefore
\begin{equation}
    \frac{dR}{d\Omega}
    =
   N  \rofoneatom = N \Phi \frac{d\sigma}{d\Omega} \,,
\end{equation}
where we use Eq.~\eqref{eq:cross} in the second equality.

\subsection{Coherent conversion in crystals}\label{app:C}

\begin{figure}[b]
\includegraphics[width=0.32\columnwidth]{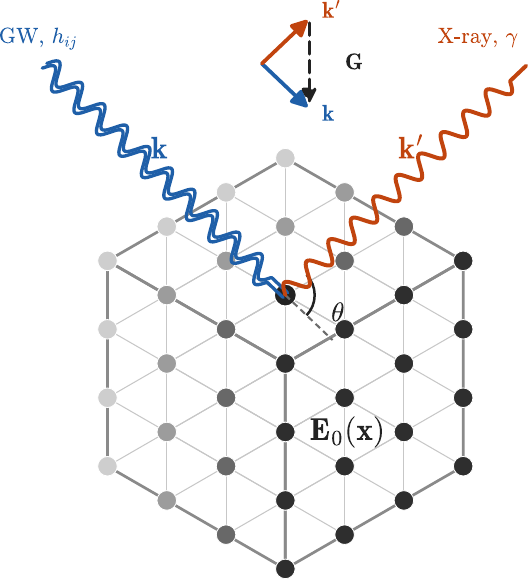}
\caption{A GW with wavevector $\mathbf{k}$ converts into an X-ray photon $\mathbf{k}'$ at a crystal lattice site via the atomic field $\mathbf{E}_0(\mathbf{x})$. Coherent emission from the periodic lattice requires the von Laue condition $\mathbf{q}=\mathbf{k}-\mathbf{k}'=\mathbf{G}$.}

\label{fig:projectedlimits}
\vspace{-0.7cm}
\end{figure}

We now extend the single-atom calculation to a macroscopic
detector in which the atoms are periodically arranged, as in a
crystal. Unlike in gases or liquids, the periodic arrangement
of atoms introduces well-defined relative phases between the
electromagnetic waves emitted from different lattice sites,
allowing for coherent interference.
To see this explicitly, consider a crystal characterized by
lattice vectors $\mathbf R$, basis positions
$\boldsymbol{\tau}_s$, and unit-cell volume $v_c$.
Being proportional to a periodic $\mathbf{E}_{0}=\sum_{\mathbf{R},s}\mathbf{E}_{\rm loc}(\mathbf{x-\mathbf{R}-\boldsymbol{\tau}_s})$, and  to $e^{i\mathbf{k}\cdot\mathbf{x}}$,
the effective polarization and magnetization can be written as
\begin{align}
\mathbf P(\mathbf x)
&=
\sum_{\mathbf R,s}e^{i\mathbf k\cdot{(\mathbf R}+\boldsymbol{\tau}_s)}\,
\mathbf P_{{\rm loc},s}
\bigl(\mathbf x-\mathbf R-\boldsymbol{\tau}_s\bigr),
&&
\text{and}
&&
\mathbf M(\mathbf x)
=
\sum_{\mathbf R,s}e\,^{i\mathbf k\cdot{(\mathbf R}+\boldsymbol{\tau}_s)}\,
\mathbf M_{{\rm loc},s}
\bigl(\mathbf x-\mathbf R-\boldsymbol{\tau}_s\bigr)\,,
\label{eq:periodic-sources}
\end{align}
Taking the Fourier transforms that enter the master formula,
Eq.~\eqref{eq:localized-field-master}, we obtain
\begin{align}
\widetilde{\mathbf P}(\mathbf k')
-\hat{\mathbf k}'\times\widetilde{\mathbf M}(\mathbf k')
&=
\left[
\sum_{\mathbf R}e^{i\mathbf q\cdot\mathbf R}
\right]
\sum_s e^{i\mathbf q\cdot\boldsymbol{\tau}_s}
\left[
\widetilde{\mathbf P}_{{\rm loc},s}(\mathbf k')
-\hat{\mathbf k}'\times
\widetilde{\mathbf M}_{{\rm loc},s}(\mathbf k')
\right],
\label{eq:crystal-factorization}
\end{align}
where $\mathbf q\equiv\mathbf k-\mathbf k'$.
The lattice sum describes interference between different
unit cells, while the remaining sum encodes the microscopic
response and interference among the basis sites within each
unit cell. Constructive interference between unit cells
occurs when $e^{i\mathbf q\cdot\mathbf R}=1$ for every
lattice vector $\mathbf R$, which requires
\begin{equation}
\mathbf q=\mathbf G,
\label{eq:Laue-condition}
\end{equation}
where $\mathbf G$ is a reciprocal-lattice vector.
Together with the kinematic relation
$q=2\omega\sin(\theta/2)$,
Eq.~\eqref{eq:Laue-condition} yields Bragg's law. Thus, when the momentum transfer satisfies the Bragg
condition, the conversion amplitudes from different
unit cells interfere constructively, leading to a
coherent enhancement of the conversion probability.

For a macroscopic crystal of volume $V$, the squared
lattice sum approaches
\begin{equation}
\left|
\sum_{\mathbf R}e^{i\mathbf q\cdot\mathbf R}
\right|^2
\longrightarrow
\frac{(2\pi)^3V}{v_c^2}
\sum_{\mathbf G}
\delta^{(3)}(\mathbf q-\mathbf G).
\label{eq:lattice-sum-limit}
\end{equation}
One factor of $v_c^{-1}$ arises from the reciprocal-lattice
sum, while the other is associated with the number
$V/v_c$ of coherently contributing unit cells.
Substituting  Eq.~\eqref{eq:crystal-factorization} into the master formula,
Eq.~\eqref{eq:localized-field-master},  and using Eq.~\eqref{eq:lattice-sum-limit} gives
\begin{align}
\frac{dR}{d\Omega}
&=
\frac{\omega^3}{32\pi^2}
\frac{(2\pi)^3V}{v_c^2}
\sum_{\mathbf G}
\delta^{(3)}(\mathbf q-\mathbf G)
\sum_{\lambda=\pm1}
\Bigg|
\sum_s e^{i\mathbf G\cdot\boldsymbol{\tau}_s}
\boldsymbol{\epsilon}_{\lambda}^{*}(\mathbf k')
\cdot
\left[
\widetilde{\mathbf P}_{{\rm loc},s}(\mathbf k')
-\hat{\mathbf k}'\times
\widetilde{\mathbf M}_{{\rm loc},s}(\mathbf k')
\right]
\Bigg|^2 .
\label{eq:crystal-cross-section}
\end{align}
In the special case in which all basis sites are symmetry-equivalent and have identical
local responses, the quantities
$\widetilde{\mathbf P}_{{\rm loc},s}$ and
$\widetilde{\mathbf M}_{{\rm loc},s}$
become independent of $s$. Then
\begin{align}
\frac{dR}{d\Omega}
=
\frac{(2\pi)^3V}{v_c^2}
\sum_{\mathbf G}
\delta^{(3)}(\mathbf q-\mathbf G)
\left|S(\mathbf G)\right|^2
\rofoneatom,
\label{eq:factorized-crystal-cross-section}
\,&&\text{with}&&S(\mathbf G)
\equiv
\sum_s e^{i\mathbf G\cdot\boldsymbol{\tau}_s}.
\end{align}
Eq.~\eqref{eq:factorized-crystal-cross-section} and the most general formula
\eqref{eq:crystal-cross-section} constitute
central results of this work. They demonstrate that
GW conversion in a crystal is
governed by Bragg diffraction. Rather than contributing
incoherently, the electromagnetic waves generated at
different lattice sites interfere with one another.
When the momentum transfer satisfies the Bragg condition,
the contributions from different unit cells add
constructively. Consequently, GW conversion obeys the
same reciprocal-lattice selection rules and exhibits
the same structure-factor dependence as conventional
Bragg diffraction.

The approach presented in this work closely parallels the treatment of X-ray
diffraction by Landau and Lifshitz~\cite{LandauEDCM}.
In their treatment, an incident X-ray field,
$\mathbf E_\gamma(\mathbf x,t)
=
\boldsymbol{\epsilon}\,
e^{i(\mathbf k\cdot\mathbf x-\omega t)}$,
induces a polarization of the electronic charge distribution
given by
\begin{equation}
\mathbf P
=
-\frac{e^2n_e(\mathbf x)}{m_e\omega^2}\,
\mathbf E_\gamma.
\end{equation}
By calculating the radiation emitted by this induced polarization,
following the same procedure used above to derive our master formula,
Landau and Lifshitz obtain the standard cross section for X-ray
scattering in crystals, including the Bragg condition for
constructive interference. The formalism developed here also reproduces the standard expressions for Bragg-enhanced Primakoff conversion in crystals, originally derived using different methods~\cite{Buchmuller:1989rb,Paschos:1993yf,Creswick:1997pg}. 

Let us now discuss two cases of interest in our work below. 
\begin{itemize}
 \item {\bf SuperCDMS:}  Ideal diamond-structure germanium provides an example in which
Eq.~\eqref{eq:factorized-crystal-cross-section} applies. Its eight sites in
the conventional cubic cell are symmetry equivalent. For a cell of side
$a_0$ and
\begin{equation}
\mathbf G=\frac{2\pi}{a_0}(h,k,l),
\end{equation}
the Ge structure factor is
\begin{equation}
S_{\rm Ge}(\mathbf G)
=
\sum_{s=1}^{8}
e^{i\mathbf G\cdot\boldsymbol{\tau}_s},
\end{equation}
where
$\boldsymbol{\tau}_1=(0,0,0)$,
$\boldsymbol{\tau}_2=a_0(0,1,1)/2$,
$\boldsymbol{\tau}_3=a_0(1,0,1)/2$,
$\boldsymbol{\tau}_4=a_0(1,1,0)/2$,
$\boldsymbol{\tau}_5=a_0(1,1,1)/4$,
$\boldsymbol{\tau}_6=a_0(1,3,3)/4$,
$\boldsymbol{\tau}_7=a_0(3,1,3)/4$, and
$\boldsymbol{\tau}_8=a_0(3,3,1)/4$. This results in 
\begin{equation}
S_{\rm Ge}(\mathbf G)
=
\left[
1+e^{i\frac{\pi}{2}(h+k+l)}
\right]
\left[
1+e^{i\pi(h+k)}
+e^{i\pi(h+l)}
+e^{i\pi(k+l)}
\right],
\label{eq:Ge-structure-factor}
\end{equation}
%
%

\item {\bf RES-NOVA:} It employs compound PbWO$_4$ crystals, for which Eq.~\eqref{eq:factorized-crystal-cross-section} does not apply, as their distinct microscopic amplitudes must remain inside
the coherent basis sum in Eq.~\eqref{eq:crystal-cross-section}. Such calculations have been computed for simpler crystals such as NaI or TeO$_2$, while for PbWO$_4$ is still a work in progress \cite{Cebrian:1998mu, Dent:2023gzl}. For our results, we adopt the incoherent treatment described above, which was also employed by the collaboration in their solar axion analysis \cite{Alloni:2026jgy}.

\end{itemize}

\subsection{Directional searches}
The coherent conversion rate in crystals depends on the
orientation of the incident GW relative to the reciprocal
lattice. This dependence can be exploited to search for localized GW signals. Here we generalize the conversion rate to an
arbitrary angular distribution of incident GWs. Let us consider a source with the angular distribution 
\begin{align}
    \frac{d^2\Phi}{d\omega\,d\Omega_k}
    =
    \frac{d\Phi}{d\omega}\,p(\Omega_k)
    \,,
&&\text{with}
&&
    \int d\Omega_k\,p(\Omega_k)=1.
\end{align}
In this case, Eq.~\eqref{eq:factorized-crystal-cross-section} generalizes to 
\begin{equation}
\frac{dR}{d\omega\,d\Omega_k d\Omega}  = \frac{d^2\Phi}{d\omega\,d\Omega_k}
\frac{(2\pi)^3V}{v_c^2}
\sum_{\mathbf G}
\delta^{(3)}(\mathbf q-\mathbf G)
\left|S(\mathbf G)\right|^2
\frac{d\sigma}{d\Omega}\Bigg|_{\substack{
    \text{single}\\
    \text{atom}\\\mathbf q=\mathbf G }}
\label{eq:master-direction}
\end{equation}
\begin{itemize}
\item For an isotropic source,  $p(\Omega_k)=1/4\pi$, we obtain
\begin{equation}
    \frac{dR}{d\omega}
    =
    \frac{d\Phi}{d\omega}
    \frac{(2\pi)^3 V}{v_c^2}
    \sum_{\mathbf G}
    \frac{\Theta(2\omega-|\mathbf G|)}
    {2\omega^2|\mathbf G|}
    |S(\mathbf G)|^2
   \frac{d\sigma}{d\Omega}\Bigg|_{\substack{
    \text{single}\\
    \text{atom}\\\mathbf q=\mathbf G }}
\end{equation}
\item For a monochromatic source $d\Phi/d\omega$=
$\Phi_0\delta(\omega-\omega_0)$
with angular distribution $p(\Omega_k)$, we instead have
\begin{equation}
\begin{aligned}
    \frac{dR}{d\omega}
    &=
    \frac{(2\pi)^3 V}{v_c^2}
    \Phi_0\delta(\omega-\omega_0)
    \sum_{\mathbf G}
    \frac{|S(\mathbf G)|^2}{\omega^2|\mathbf G|}
    \int d\Omega_k\,p(\Omega_k)
    \delta\left(
        \hat{\mathbf k}\cdot\hat{\mathbf G}
        -\frac{|\mathbf G|}{2\omega}
    \right)
    \frac{d\sigma}{d\Omega}\Bigg|_{\substack{
    \text{single}\\
    \text{atom}\\\mathbf q=\mathbf G }}\,.
\end{aligned}
\end{equation}

\end{itemize}
These equations make explicit the directional selectivity
of coherent GW-to-photon conversion: for a monochromatic
source, only incident directions satisfying the Bragg
condition contribute to the signal. Consequently, changing
the crystal orientation modifies the expected event rate
for an anisotropic GW flux. This provides the basis for
directional searches using crystalline targets, analogous
to established techniques in X-ray crystallography (Bragg's method).

\section{Direct-Detection experiments}\label{app:dd}

As discussed in the main text, GW-to-photon conversion in the Coulomb field of an atom produces a photon that can deposit its energy in the detector, giving rise to an electronic-recoil signal analogous to that considered in solar axion searches via the inverse Primakoff. In this appendix, we describe the experimental data sets, background models and detector-response assumptions used in this work.

\begin{itemize}
    
\item \textbf{XENONnT.} We use the electronic-recoil spectrum reported in Ref.~\cite{XENON:2022ltv} with  a total exposure of $1.16$ tonne-year. The analysis covers reconstructed energies between $1$ and $140$ keV. We use the observed binned data and the best-fit background model of the same reference. For the detector response, we adopt the energy-dependent detection efficiency reported in Ref.~\cite{XENON:2022ltv}, together with the skew-Gaussian energy resolution reported by the collaboration \cite{XENON:2024mlv}.

\item \textbf{PandaX-4T.} We use the electronic-recoil spectrum reported in Ref.~\cite{PandaX:2025tls}, which covers reconstructed energies between $20$ and $2800$ keV, extending the energy range of previous solar axion searches via inverse Primakoff \cite{PandaX:2024cic}. The experimental spectrum and background are taken directly from the collaboration's data release. We adopt the energy resolution and detection efficiencies reported in Ref.~\cite{PandaX:2024sds}, together with a combined exposure of $0.44$ tonne-year, consistent with the $37.8$ kg-year of $^{136}$Xe reported in Ref.~\cite{PandaX:2025tls}. Both analyses consider single-site (SS) events. Accordingly, we use the reported SS selection efficiency together with the quality-cut efficiencies, under the idealized assumption that the outgoing photon deposits its full energy in a localized interaction.  This approximation is expected to be reliable at low energies, where photons are absorbed over short distances. At MeV energies, however, Compton-like interactions become increasingly important and can produce multiple-site (MS) events, or SS events with incomplete energy deposition \cite{PandaX:2024sds}. The PandaX collaboration has investigated the energy dependence of the SS fractions \cite{PandaX:2022kwg}, as well as the effects of partial energy depositions and MS reconstructions \cite{PandaX-4T:2025jel}. However, the fraction of SS events coming from internally produced MeV photons remains to be quantified. Our limits are therefore subject to the corresponding uncertainties in the MeV regime. Nevertheless, since both the noise-equivalent strain and the limit on the strain amplitude scale with the inverse of the square root of the signal-detection efficiency, even a constant order-of-magnitude reduction in the assumed efficiency would weaken the limit only by a factor of order $\sim 3$.

\item \textbf{XLZD.} We take an exposure of $1000$ tonne-year, corresponding to the long-term goal of the collaboration \cite{XLZD:2024nsu}. For the background model, we use the electronic-recoil contributions reported in \cite{XLZD:2024nsu,Aalbers:2024qqb} over the energy window $[1,100]$ keV, consistent with the background components considered in the low-energy electronic-recoil analysis by LZ, which also includes a search for solar axions via inverse Primakoff \cite{LZ:2025zpw}. For the detector response, we adopt the energy resolution and detection efficiency already reported for XENONnT \cite{XENON:2022ltv, XENON:2024mlv}, as XLZD is expected to achieve detector performance comparable to that of the existing ton-scale xenon experiments~\cite{XLZD:2024nsu}.

\item \textbf{RES-NOVA.} We consider an exposure of $2.4$ tonne-year, following the projected goals of the collaboration \cite{RES-NOVACollaboration:2025stq}. For the background model, we use the total electron/photon spectrum reported in Ref.~\cite{Alloni:2026jgy}, extended up to $1$ MeV with data provided by the RES-NOVA Collaboration (private communication). We adopt a Gaussian energy resolution, a $1$ keV energy threshold and a smooth error function for the detection efficiency. 

\item \textbf{SuperCDMS.} For our analysis, we adopt the benchmark values considered in Ref.~\cite{Dent:2023gzl}, which are consistent with the SNOLAB 2025 report~\cite{SNOLAB:2025vfr}. In addition, we assume a $1$ keV binning over the $[1,30]$ keV energy interval, and use the energy resolution of the same reference.   

\end{itemize}

\end{document}